\documentclass[letterpaper]{article}
\ifcsname lx@frontmatterhere\endcsname
\usepackage{hyperref}
\else
\usepackage{aaai2027}
\fi
\usepackage[hyphens]{url}
\usepackage{graphicx}
\usepackage{natbib}
\usepackage{caption}
\usepackage{amsmath}
\usepackage{amssymb}
\usepackage{booktabs}
\usepackage{array}
\usepackage{tabularx}
\usepackage{multirow}

\ifcsname lx@frontmatterhere\endcsname
\newcolumntype{C}[1]{c}
\newcolumntype{Y}{c}
\else
\newcolumntype{C}[1]{>{\centering\arraybackslash}m{#1}}
\newcolumntype{Y}{>{\centering\arraybackslash}X}
\fi

\title{GSIP-QA: Gaussian Structural Information Perception for No-Reference 3D Gaussian Splatting Quality Assessment}
\ifcsname lx@frontmatterhere\endcsname
\author{\mbox{Ruijie Sun\quad Jian Xiong\textsuperscript{*}\quad Mingkai Chen}}
\else
\author{Ruijie Sun, Jian Xiong\thanks{Corresponding author: Jian Xiong (jxiong@njupt.edu.cn).}, Mingkai Chen}
\fi
\ifcsname lx@frontmatterhere\endcsname
\makeatletter
\def\affiliations#1{\lx@add@frontmatter{ltx:date}[role=affiliation]{#1}}
\makeatother
\fi
\affiliations{
Nanjing University of Posts and Telecommunications\\
b24013013@njupt.edu.cn, jxiong@njupt.edu.cn, mkchen@njupt.edu.cn
}

\begin{document}

\maketitle

\begin{abstract}
No-reference 3D Gaussian Splatting (3DGS) quality assessment predicts the perceptual quality of reconstructed scenes without a pristine reference. Existing methods mainly rely on rendered-view and native Gaussian representations, but provide only limited explicit modeling of local relational geometry among neighboring Gaussian primitives. To address this gap, we introduce Gaussian Relational Geometry (GRG), which organizes local relation instances as chain and closure relations. GRG characterizes spatial separation, relative orientation, and directional evolution using log edge length, unsigned normal angle, and direction drift, respectively. Representative relation selection and type-wise aggregation yield a compact sample-level GRG descriptor. A structured readout then maps this descriptor to a GRG representation. Building on GRG, GSIP-QA combines rendered-view, native Gaussian, and GRG representations for quality prediction. Experiments on 3DGS-QA and MUGSQA show that GSIP-QA outperforms all compared methods across all reported metrics, establishing new state-of-the-art results. These results indicate that local relational geometry provides complementary information for 3DGS quality assessment.
\end{abstract}

\noindent\textbf{Code} --- \url{https://github.com/Gary06910/GSIP-QA}

\section{Introduction}

3D Gaussian Splatting (3DGS) represents scenes with anisotropic Gaussian primitives and supports efficient novel-view rendering \cite{kerbl2023}. As 3DGS is applied to immersive visualization and interactive digital content, reconstruction quality assessment has become increasingly important. Recent studies have developed subjective quality datasets, benchmarks, and no-reference methods that predict the mean opinion score (MOS) from 3DGS representations and rendered views \cite{wan2026,chen2026}. In addition to distinguishing the overall quality of different scenes, no-reference methods must also identify quality differences between same-content reconstructions with similar overall appearances.

Existing no-reference 3DGS quality assessment methods mainly rely on rendered-view representations and native Gaussian representations. The former describe the final visible appearance, whereas the latter encode primitive attributes such as centers, scales, rotations, opacity, and spherical harmonic coefficients. However, explicit modeling of local relational geometry among neighboring Gaussian primitives remains limited in both representation types. For same-content reconstructions, similar semantics and overall layouts may produce similar rendered-view representations. Native Gaussian representations that encode individual primitives and then apply global aggregation may also attenuate local differences arising from the relative configurations of multiple neighboring Gaussian primitives. Local relational geometry among Gaussian primitives therefore needs to be modeled explicitly at the neighborhood level.

\begin{figure*}[t]
\centering
\includegraphics[width=\textwidth]{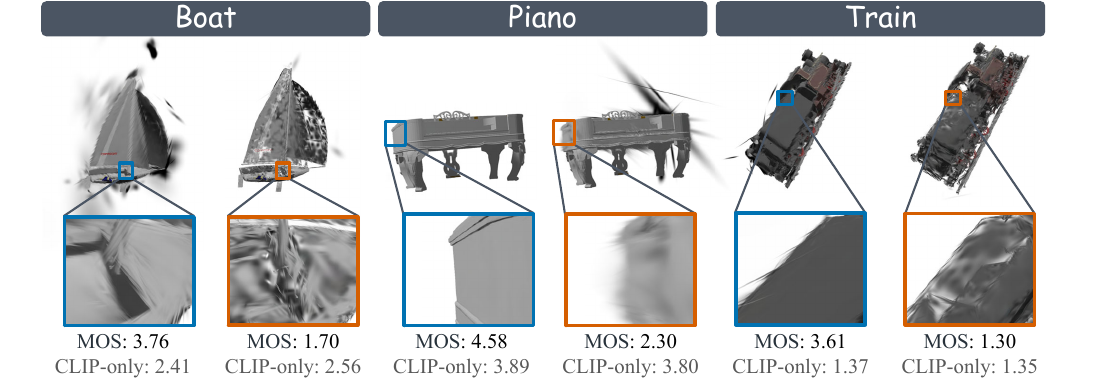}
\caption{Same-content high- and low-quality 3DGS examples and their local appearance differences.}
\label{fig:motivation}
\end{figure*}

Figure~\ref{fig:motivation} shows three same-content pairs with different subjective quality. Although their full views have similar semantic content and overall layouts, local regions still exhibit differences in boundaries, fine structures, and local morphology. The CLIP rendered-view branch assigns similar scores to the two reconstructions in some pairs or reverses their quality ordering. This observation indicates that rendered-view representations do not reliably distinguish such reconstructions and motivates explicit modeling of local relational geometry among neighboring Gaussian primitives.

Converting local relational geometry into a sample-level quality representation raises three issues. First, 3DGS primitives lack explicit topology, so local relations reflecting their relative configurations must be constructed from spatial neighborhoods without a predefined structure. Second, a sample may produce numerous redundant relations and a few extreme instances. Direct aggregation can bias the resulting statistics toward frequent patterns or outliers, requiring a stable, compact sample-level description. Third, chain and closure relations organize neighborhoods differently, and premature mixing may weaken their structural differences and type information.

To address these issues, we introduce Gaussian Relational Geometry (GRG), which organizes chain and closure relation instances and uses direction drift, unsigned normal angle, and log edge length to characterize directional evolution, relative orientation, and spatial separation, respectively. A chain relation represents continuous changes along an open local sequence, whereas a closure relation adds a return edge to characterize start-to-end consistency, thereby preserving the organizational difference between the two relation types. To reduce the effects of redundant candidates and a small number of extreme instances on sample-level aggregation, GRG selects instances near each type's robust center. Type-wise aggregation and structured readout produce the GRG representation used for fusion. Gaussian Structural Information Perception for Quality Assessment (GSIP-QA) then fuses the GRG, rendered-view, and native Gaussian representations for quality prediction. Experiments on 3DGS-QA and MUGSQA demonstrate the consistently superior performance of GSIP-QA across all reported metrics.

The main contributions are as follows:

\begin{enumerate}
\item We introduce local relational geometry among neighboring Gaussian primitives into no-reference 3DGS quality assessment as explicit structural information distinct from rendered-view appearance and native Gaussian attributes. Ablation results for representation-stream combinations show that GRG provides complementary information to the two-stream baseline combining rendered-view and native Gaussian representations.

\item We introduce GRG, which organizes local relation instances as chain relations and closure relations. Direction drift captures directional evolution, unsigned normal angle describes relative orientation, and log edge length characterizes spatial separation. Representative relation selection reduces the effects of redundant candidates and extreme instances while preserving the organizational difference between the two relation types.

\item We develop GSIP-QA, which fuses the rendered-view representation, the native Gaussian representation, and the GRG representation for quality prediction. Extensive experiments show that GSIP-QA achieves state-of-the-art (SOTA) performance on both datasets.
\end{enumerate}

\section{Related Work}

Quality assessment for 3DGS and novel-view synthesis spans static and dynamic scenes, 3DGS compression, and image and video quality, from subjective datasets to no-reference prediction. Relevant studies include GS-QA, the 3DGS compression quality benchmark, 3DGS-IEval-15K, 3DGS-VBench, GScomp-QA, Dynamic NVS, and MUGSQA \cite{martin2025,yang2024,xing2025ieval,xing2025vbench,martin2026,zhang2026dynamic,chen2026}. On 3DGS-QA, GSOQA used FPS and KNN for local grouping, extracted local representations with Gaussian-MAE, and modeled spatial and attribute dependencies within each region through GAT \cite{wan2026}. Another method combined vision-language features with Gaussian attributes for quality prediction \cite{han2026}. We instead model local relational geometry among neighboring Gaussian primitives as an independent GRG stream alongside rendered-view and native Gaussian representations.

\begin{figure*}[t]
\centering
\includegraphics[width=\textwidth]{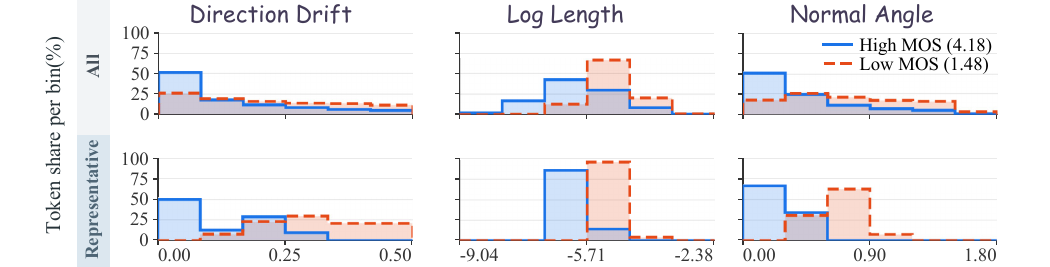}
\caption{Distributions of GRG relational measurements before and after representative relation selection.}
\label{fig:representative-selection}
\end{figure*}

Rendered views reflect visible appearance and projection distortions. SSIM and LPIPS measure full-reference image differences using structural similarity and deep perceptual features, respectively \cite{wang2004,zhang2018}. In the no-reference setting, CLIP-IQA uses pretrained vision-language representations for image quality prediction, FAST-VQA uses spatiotemporal video modeling, and NVS-SQA aggregates multi-view representations for novel-view synthesis \cite{radford2021,wang2023clipiqa,wu2022,qu2026}. SAF-Net fuses multi-view texture projections with object-mask and LBP representations to enhance structural distortion perception in the projection domain \cite{xiong2026safnet}. These methods capture appearance and cross-view cues but not local relational geometry among native three-dimensional primitives.

Point cloud and mesh quality assessment has explored multi-view projection, cross-domain learning, learned native representations, and multimodal semantic modeling \cite{liu2021,yang2022itpcqa,liu2023,zhang2023mmpcqa,liu2025}. In the native point-cloud domain, existing methods model spatial structure and long-range dependencies by aggregating geometry and color gradients or combining cellular and global features \cite{wang2023nonlocal,xiong2026canet}. GraphSIM measures full-reference point cloud quality through graph similarity, while no-reference methods for colored point clouds and meshes also indicate that native geometry and appearance attributes can support perceptual quality prediction \cite{yang2022graphsim,zhang2022}. However, point clouds commonly construct local structures from spatial neighborhoods, whereas meshes have explicit face connectivity. Both data organizations differ from a Gaussian primitive representation consisting of centers, scales, rotations, opacity, and spherical harmonic coefficients. Relational modeling of Gaussian primitives therefore still needs to accommodate the representational characteristics of 3DGS.

Local geometry modeling relies on neighborhood organization and feature extraction. PointNet++ learns point-set representations through hierarchical neighborhoods, whereas DGCNN uses dynamic graphs \cite{qi2017,wang2019dgcnn}. FPFH, LoGDesc, and CurveNet characterize geometry using local statistics, feature aggregation, and curve-based organization, while NetVLAD globally aggregates local features \cite{rusu2009,slimani2024,xiang2021,arandjelovic2016}. Unlike these point-cloud methods, GRG targets anisotropic Gaussian primitives and organizes topology-free neighborhoods into chain and closure relations, providing independent structural information for quality prediction.

\section{Motivation}

Figure~\ref{fig:motivation} shows same-content 3DGS reconstructions that have similar overall appearances but local differences, including blurred boundaries, spikes, and holes. These reconstructions have different subjective quality levels. Rendered-view and native Gaussian representations provide important quality information but do not explicitly characterize the geometric organization of neighboring primitives. We therefore introduce GRG to describe local relational geometry among neighboring Gaussian primitives explicitly.

\subsection{Local Gaussian Relational Geometry}

Gaussian centers can be used to construct spatial neighborhoods. However, an individual Gaussian primitive describes only its own attributes, and a single adjacency edge captures only the local relation between a pair of primitives. Neither readily characterizes continuous changes in direction, orientation, and separation among multiple neighboring Gaussian primitives. Without relying on a predefined mesh topology, GRG therefore organizes neighboring Gaussian primitives into short ordered paths so that local relations unfold along the node order. These short ordered paths form the basic units for constructing relation instances in GRG.

GRG describes local relation instances using three relational measurements. Direction drift reflects directional evolution during path propagation, the unsigned normal angle measures the angle between neighborhood reference-plane normals, and log edge length characterizes local spatial separation. Together, these measurements characterize local Gaussian relational geometry.

The same local triplet $(i,j,k)$ can form a chain relation $i \rightarrow j \rightarrow k$ and a closure relation $i \rightarrow j \rightarrow k \rightarrow i$. A chain relation describes continuous changes in direction, orientation, and separation along an open local sequence. A closure relation adds a return edge to examine local geometric consistency after the sequence closes from end to start. The two relation types share some relational measurements but correspond to different organizational contexts. GRG therefore models them separately to avoid prematurely mixing their type information.

\subsection{Representative Relation Selection}

Each 3DGS sample can generate many instances of both chain relations and closure relations, including redundant candidates and a small number of extreme instances. Directly averaging all candidates is susceptible to long-tailed distributions, whereas a maximum or minimum may be dominated by extreme instances. Within each relation type, GRG therefore selects representative instances close to the robust center of the group. This selection reduces the effects of redundant candidates and extreme instances on aggregation.

Figure~\ref{fig:representative-selection} uses a pair of same-content high- and low-quality samples from 3DGS-QA as an example and compares the empirical distributions of the three GRG relational measurements before and after selection. In this example, the high- and low-quality distributions overlap less after selection and exhibit clearer separation. The selected relation instances are then aggregated and read out to form a GRG representation, which GSIP-QA uses together with rendered-view representations and native Gaussian representations for quality prediction.

\begin{figure*}[t]
\centering
\includegraphics[width=\textwidth]{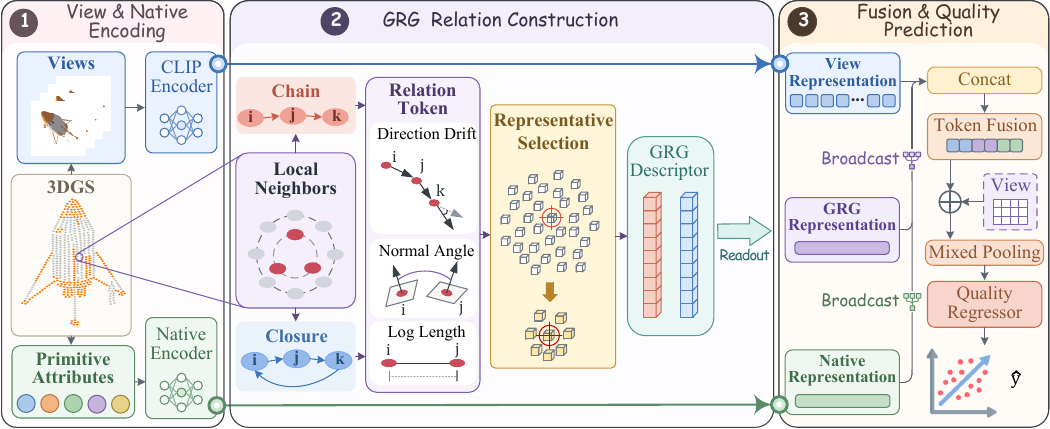}
\caption{Overall framework of GSIP-QA.}
\label{fig:framework}
\end{figure*}

\section{Proposed Method}

\subsection{Overall Framework}

Consider a 3DGS sample consisting of $N$ Gaussian primitives and $V$ rendered views. As shown in Figure~\ref{fig:framework}, GSIP-QA contains three parallel representation streams: the rendered-view, native Gaussian, and GRG streams. The rendered-view branch uses CLIP to encode each view separately, producing a representation for each view. The native Gaussian branch encodes primitive attributes, including centers, opacity, scales, rotations, and spherical harmonic coefficients, and then applies sample-level aggregation and mapping to obtain a sample-level native Gaussian representation. In local neighborhoods, the GRG branch constructs chain relations and closure relations, organizes the three relational measurements into relation tokens, forms a GRG descriptor through representative relation selection and type-wise aggregation, and obtains a sample-level GRG representation through structured readout. The three representations are mapped into a common $H$-dimensional space. The native Gaussian and GRG representations are broadcast to the $V$ view positions and fused with the corresponding rendered-view representations on a view-wise basis. Mixed view pooling and quality regression are then applied to the fused representations to obtain the predicted score $\hat{y}$. GRG refers to the local relational geometry feature introduced in this work, whereas GSIP-QA denotes the complete method that fuses the three representations for quality prediction.

\subsection{Chain and Closure Relations}

An individual Gaussian primitive or a single adjacency edge does not readily describe relational variation across a continuous neighborhood. GRG therefore constructs short ordered relation paths over Gaussian centers. It first builds a KNN graph and applies principal component analysis (PCA) to the coordinates of each neighborhood to obtain a local reference plane and its normal. The resulting plane provides a reference for direction projection and unsigned normal angle calculation. A limited number of anchors are then selected deterministically. For each anchor $i$, ordered triplets $(i,j,k)$ form chain relations $i \rightarrow j \rightarrow k$, while closure tuples $(i,j,k,i)$ form closure relations $i \rightarrow j \rightarrow k \rightarrow i$. The return edge $k \rightarrow i$ does not require the terminal node and the anchor to be adjacent in the KNN graph. The numbers of anchors and two-hop candidates are limited to control the scale of the relation-instance set. This construction converts a Gaussian set without explicit topology into local relation instances with an ordered sequence of nodes, providing a basis for computing the three relational measurements consistently.

To propagate a direction across different local tangent planes, let the path be $\rho=(v_0,\ldots,v_L)$, where $v_0=i$ and $v_1=j$, and let $\mathbf{p}_a$ and $\mathbf{n}_a$ denote the center and unit normal of node $a$, respectively. The first edge is projected onto the tangent plane at the starting node, after which the direction is reprojected node by node along the path:

\begin{equation}
\begin{aligned}
\Pi_a(\mathbf{v}) &= \mathbf{v}-(\mathbf{v}^{\top}\mathbf{n}_a)\mathbf{n}_a,
\quad \mathbf{v}\in\mathbb{R}^{3},\\
\mathbf{u}_0 &=
\frac{\Pi_i(\mathbf{p}_j-\mathbf{p}_i)}
{\left\|\Pi_i(\mathbf{p}_j-\mathbf{p}_i)\right\|_2},\\
\mathbf{u}_{t+1} &=
\frac{\Pi_{v_{t+1}}(\mathbf{u}_t)}
{\left\|\Pi_{v_{t+1}}(\mathbf{u}_t)\right\|_2},
\quad t=0,\ldots,L-1.
\end{aligned}
\label{eq:direction-propagation}
\end{equation}

Node-by-node reprojection preserves the tangent-plane constraint at each intermediate node, so the deviation between $\mathbf{u}_L$ and $\mathbf{u}_0$ reflects the accumulated directional change along the path. For a closure relation, the path eventually returns to the tangent plane at the anchor, allowing the initial and final directions to be compared in the same local reference plane.

GRG retains three relational measurements. Direction drift $D_\rho$ measures the net angle between the initial and final directions after propagation, the unsigned normal angle $A_{ab}$ removes the effect of the sign ambiguity of local normals, and log edge length $\ell_{ab}$ characterizes the spatial separation between neighboring Gaussian primitives:

\begin{equation}
\begin{aligned}
D_\rho &= \arccos\!\left(\operatorname{clip}
\left(\mathbf{u}_L^{\top}\mathbf{u}_0,-1,1\right)\right),\\
A_{ab} &= \arccos\!\left(\operatorname{clip}
\left(\left|\mathbf{n}_a^{\top}\mathbf{n}_b\right|,0,1\right)\right),\\
\ell_{ab} &= \log\!\left(\left\|\mathbf{p}_b-\mathbf{p}_a\right\|+\epsilon\right).
\end{aligned}
\label{eq:grg-measurements}
\end{equation}

To represent chain and closure relations in a common format while retaining their type differences, the relation-type indicator is placed in the first slot of an 8-dimensional relation token:

\begin{equation}
\begin{aligned}
\mathbf{t}_{ijk}^{\mathrm{ch}}
&= \bigl[0,D_{(i,j,k)},\ell_{ij},\ell_{jk},
0,A_{ij},A_{jk},0\bigr],\\
\mathbf{t}_{ijk}^{\mathrm{cl}}
&= \bigl[1,D_{(i,j,k,i)},\ell_{ij},\ell_{jk},
\ell_{ki},A_{ij},A_{jk},A_{ki}\bigr].
\end{aligned}
\label{eq:relation-tokens}
\end{equation}

For a chain relation, zeros occupy the slots for the third edge and its normal angle, whereas a closure relation retains the corresponding measurements for all three edges. Both relation types use the same slot layout, and the first slot identifies the relation type. This common layout allows the two types to share the selection and statistical aggregation procedures while retaining their type indicators and valid-slot differences.

\subsection{Representative Relation Selection and Descriptor Construction}

To reduce the effects of redundant candidates and extreme values on aggregation, GRG independently selects, within each relation type, relation tokens that are close to the robust center. For $c\in\{\mathrm{ch},\mathrm{cl}\}$, let $\mathcal{I}^c=\{1,\ldots,M_c\}$ be the candidate index set, let $\mathbf{t}_p^c$ be the $p$-th token, and let $\mathbf{x}_p^c\in\mathbb{R}^7$ be its numerical vector after removing the type slot. The median and MAD are computed slot by slot:

\begin{equation}
\begin{aligned}
m_r^c &= \underset{p\in\mathcal{I}^c}{\operatorname{median}}\,
x_{p,r}^c,\\
s_r^c &= \underset{p\in\mathcal{I}^c}{\operatorname{median}}\,
\left|x_{p,r}^c-m_r^c\right|,\\
\widetilde{s}_r^c &= \max\!\left(s_r^c,\epsilon_{\mathrm{MAD}}\right),\\
d_p^c &= \sqrt{\frac{1}{7}\sum_{r=1}^{7}
\left(\frac{x_{p,r}^c-m_r^c}{\widetilde{s}_r^c}\right)^2}.
\end{aligned}
\label{eq:robust-distance}
\end{equation}

The constant $\epsilon_{\mathrm{MAD}}>0$ prevents division by zero in constant slots. A smaller $d_p^c$ indicates that the token is closer to the robust center of its relation type.

For each relation type, the tokens are sorted in ascending order of robust distance using a stable sort, and at most $K_{\mathrm{rep}}$ relation tokens are retained, where $K_{\mathrm{rep}}$ is the within-type selection budget:

\begin{equation}
\begin{aligned}
\pi_c &=
\underset{p\in\mathcal{I}^c}{\operatorname{argsort}^{\mathrm{stable}}}\,
d_p^c,\\
\mathcal{S}^c &=
\left\{\pi_c(r)\mid
r=1,\ldots,\min\!\left(K_{\mathrm{rep}},M_c\right)\right\},\\
\mathcal{R}^c &=
\left\{\mathbf{t}_p^c\mid p\in\mathcal{S}^c\right\}.
\end{aligned}
\label{eq:representative-selection}
\end{equation}

The index set $\mathcal{S}^{c}$ identifies the selected representative tokens, which form the token set $\mathcal{R}^{c}$. Stable sorting retains the original order under ties. Selection determines which instances enter aggregation, and subsequent type-wise aggregation forms the GRG descriptor.

After selection, the robust distance is no longer used to construct the descriptor. For $\mathbf{t}_p^c\in\mathcal{R}^c$, let $D_p$ denote its direction drift, and let $E_p^c$ and $A_p^c$ denote its valid log edge lengths and unsigned normal angles, respectively. The corresponding measurements from tokens of the same type are flattened and collected as

\begin{equation*}
\begin{aligned}
\mathcal{D}^c
&= \biguplus_{\mathbf{t}_p^c\in\mathcal{R}^c}\{D_p\},
&\mathcal{E}^c
&= \biguplus_{\mathbf{t}_p^c\in\mathcal{R}^c}E_p^c,
&\mathcal{A}^c
&= \biguplus_{\mathbf{t}_p^c\in\mathcal{R}^c}A_p^c.
\end{aligned}
\end{equation*}

The type-specific blocks and GRG descriptor are then constructed as follows:

\begin{equation}
\begin{aligned}
\mathbf{a}^c
&= \bigl[
\operatorname{mean}(\mathcal{D}^c),
\operatorname{median}(\mathcal{D}^c),\\
&\hspace{2.2em}
\operatorname{MAD}(\mathcal{D}^c),
Q_{0.9}(\mathcal{D}^c)
\bigr],\\
\mathbf{b}^c
&= \bigl[
\operatorname{mean}(\mathcal{E}^c),
\operatorname{MAD}(\mathcal{E}^c),\\
&\hspace{2.2em}
\operatorname{mean}(\mathcal{A}^c),
\operatorname{MAD}(\mathcal{A}^c)
\bigr],\\
\mathbf{z}^c &= \mathbf{a}^c \mathbin{\|} \mathbf{b}^c
\in\mathbb{R}^8,\\
\mathbf{z}_{\mathrm{GRG}}
&= \mathbf{z}^{\mathrm{ch}}\mathbin{\|}\mathbf{z}^{\mathrm{cl}}
\in\mathbb{R}^{16}.
\end{aligned}
\label{eq:grg-descriptor}
\end{equation}

The resulting GRG descriptor comprises an 8-dimensional chain-relation block and an 8-dimensional closure-relation block, preserving the correspondence to the two relation types.

\begin{table*}[t]
\centering
\begingroup
\renewcommand{\tabularxcolumn}[1]{m{#1}}
\setlength{\tabcolsep}{3pt}
\begin{tabularx}{\textwidth}{@{}C{0.065\textwidth}|C{0.135\textwidth}|Y|Y|Y|Y|Y|Y|Y|Y@{}}
\hline
\multirow[c]{2}{*}{Type} & \multirow[c]{2}{*}{Method} & \multicolumn{4}{c|}{3DGS-QA} & \multicolumn{4}{c}{MUGSQA} \\
\cline{3-6}
\cline{7-10}
& & PLCC & SRCC & KRCC & RMSE & PLCC & SRCC & KRCC & RMSE \\
\hline
\multirow[c]{7}{*}{IQA}
& NIQE & -0.5576 & -0.5815 & -0.4107 & -- & -0.1474 & -0.0484 & -0.0257 & -- \\
& PIQE & -0.5139 & -0.5224 & -0.3555 & -- & 0.0521 & 0.1786 & 0.1285 & -- \\
& SSIM & 0.2936 & 0.3117 & 0.2523 & 1.2459 & 0.3686 & 0.3695 & 0.2496 & 1.2635 \\
& LPIPS & 0.3437 & 0.3408 & 0.2740 & 1.6182 & 0.4165 & 0.4428 & 0.3009 & 1.2358 \\
& HyperIQA & 0.7965 & 0.7748 & 0.5773 & \underline{0.6019} & \underline{0.7983} & \underline{0.7893} & \underline{0.5825} & \underline{0.8365} \\
& DBCNN & 0.7732 & \underline{0.7798} & 0.5805 & 0.7373 & 0.7912 & 0.7722 & 0.5755 & 0.8397 \\
& CLIP-IQA & 0.6973 & 0.6808 & 0.4910 & 0.7167 & 0.7475 & 0.7392 & 0.5372 & 0.9268 \\
\hline
\multirow[c]{1}{*}{VQA} & FAST-VQA & 0.2151 & 0.1829 & 0.1299 & 0.9877 & 0.6888 & 0.6674 & 0.4723 & 0.9868 \\
\hline
\multirow[c]{3}{*}{3DQA}
& GSOQA & \underline{0.8213} & 0.7738 & \underline{0.5896} & 1.0798 & -- & -- & -- & -- \\
& MM-PCQA & 0.1758 & 0.2019 & 0.1342 & 1.6574 & 0.5715 & 0.6287 & 0.4475 & 1.3707 \\
& GSIP-QA & \textbf{0.8685} & \textbf{0.8540} & \textbf{0.6822} & \textbf{0.5224} & \textbf{0.8349} & \textbf{0.8218} & \textbf{0.6210} & \textbf{0.7860} \\
\hline
\end{tabularx}
\endgroup

\parbox{\textwidth}{\textit{Note:} NIQE and PIQE scores were negated to align their quality direction with MOS.}
\caption{Performance comparison of GSIP-QA and other methods on 3DGS-QA and MUGSQA.}
\label{tab:performance-comparison}
\end{table*}

\subsection{Structured GRG Readout and GSIP-QA Quality Prediction}

The structured readout uses a flat branch to model cross-slot combinations and a grouped branch to preserve the type correspondence between chain and closure relations. Let $\phi_f:\mathbb{R}^{16}\rightarrow\mathbb{R}^{H}$ and $\phi_g:\mathbb{R}^{8}\rightarrow\mathbb{R}^{H}$ denote the flat mapping and shared grouped mapping, respectively, and let $\mathbf{e}^c\in\mathbb{R}^{H}$ be a type embedding:

\begin{equation}
\begin{aligned}
\mathbf{h}_{\mathrm{flat}}
&= \phi_f(\mathbf{z}_{\mathrm{GRG}}),\\
\mathbf{g}_c
&= \phi_g(\mathbf{z}^c)+\mathbf{e}^c,\\
\omega_c
&= \frac{
\exp\!\left(\mathbf{w}^{\top}\tanh(\mathbf{W}\mathbf{g}_c)\right)}
{\displaystyle\sum_{r\in\{\mathrm{ch},\mathrm{cl}\}}
\exp\!\left(\mathbf{w}^{\top}\tanh(\mathbf{W}\mathbf{g}_r)\right)},\\
\mathbf{h}_{\mathrm{GRG}}
&= \mathbf{h}_{\mathrm{flat}}
+\sigma(\gamma)\operatorname{LN}\!\left(
\sum_{c\in\{\mathrm{ch},\mathrm{cl}\}}\omega_c\mathbf{g}_c
\right).
\end{aligned}
\label{eq:structured-readout}
\end{equation}

The parameters $\mathbf{W}\in\mathbb{R}^{H\times H}$, $\mathbf{w}\in\mathbb{R}^{H}$, and $\gamma\in\mathbb{R}$ are learnable. $\sigma$ is the sigmoid function, and $\operatorname{LN}$ denotes layer normalization. The resulting $\mathbf{h}_{\mathrm{GRG}}\in\mathbb{R}^{H}$ is the sample-level GRG representation.

The representations $\mathbf{h}_v$, $\mathbf{h}_{\mathrm{native}}$, and $\mathbf{h}_{\mathrm{GRG}} \in \mathbb{R}^{H}$ correspond to the $v$-th rendered view, the native Gaussian stream, and the GRG stream. The latter two representations are broadcast to each view position to construct fusion tokens:

\begin{equation}
\begin{aligned}
\mathbf{t}_v
&= \phi_F\!\left(
\mathbf{h}_v\mathbin{\|}\mathbf{h}_{\mathrm{native}}
\mathbin{\|}\mathbf{h}_{\mathrm{GRG}}
\right)+\mathbf{e}_v,\\
\alpha_v
&= \operatorname{softmax}_v\!\left(
\frac{q_a(\mathbf{t}_v)}{\tau}
\right),\\
\mathbf{h}
&= \eta\frac{1}{V}\sum_{v=1}^{V}\mathbf{t}_v
+(1-\eta)\sum_{v=1}^{V}\alpha_v\mathbf{t}_v,\\
\eta&=\sigma(\beta),
\qquad
\hat{y}=q(\mathbf{h}).
\end{aligned}
\label{eq:quality-prediction}
\end{equation}

In Eq.~\eqref{eq:quality-prediction}, $\phi_F:\mathbb{R}^{3H}\rightarrow\mathbb{R}^{H}$ denotes the fusion mapping, $\mathbf{e}_v\in\mathbb{R}^{H}$ the view-position embedding, and $q_a:\mathbb{R}^{H}\rightarrow\mathbb{R}$ the attention scoring function. The function $\operatorname{softmax}_v$ normalizes over the $V$ views, $\tau>0$ is the temperature, $\beta$ is a learnable scalar, and $q$ is the quality regressor.

For a batch of size $B$, $\hat{y}_\xi$ and $y_\xi$ denote the predicted score and MOS of the $\xi$-th sample. The set $\mathcal{P}$ contains the within-batch sample pairs with unequal MOS values. For each pair, define $s_{\xi\zeta}=\operatorname{sgn}(y_\xi-y_\zeta)$ and $m_{\xi\zeta}=s_{\xi\zeta}(\hat{y}_\xi-\hat{y}_\zeta)$. The training objective is

\begin{equation}
\begin{aligned}
\mathcal{L}
&= \mathcal{L}_{\mathrm{MSE}}
+\lambda_{\mathrm{rank}}\mathcal{L}_{\mathrm{rank}},
\qquad \lambda_{\mathrm{rank}}\ge 0,\\
\mathcal{L}_{\mathrm{MSE}}
&= \frac{1}{B}\sum_{\xi=1}^{B}
\left(\hat{y}_\xi-y_\xi\right)^2,\\
\mathcal{L}_{\mathrm{rank}}
&= \frac{1}{|\mathcal{P}|}
\sum_{(\xi,\zeta)\in\mathcal{P}}
\operatorname{softplus}\!\left(-m_{\xi\zeta}\right).
\end{aligned}
\label{eq:training-objective}
\end{equation}

\section{Experimental Results}

\subsection{Experimental Setup}

We evaluated GSIP-QA on 3DGS-QA \cite{wan2026} and MUGSQA \cite{chen2026}. 3DGS-QA contains 225 reconstructions from 15 contents, and the MUGSQA main dataset contains 1,970 samples from 55 contents. Both used five-fold content-disjoint cross-validation. All trainable comparison methods used the same sample identifiers, MOS values, and data splits. Within each fold, feature-normalization parameters were estimated only from the training partition and then applied to the corresponding validation and test partitions. Across both datasets, we used the same GRG construction procedure, retaining up to 64 representative relations of each type per sample, together with AdamW, 12 views per sample, a frozen CLIP ViT-L/14 encoder, and a dropout rate of 0.1.

We evaluated PLCC, SRCC, KRCC, and RMSE. Higher values of the first three metrics indicate stronger correlations with MOS, whereas lower RMSE indicates smaller prediction error. All metrics were computed from raw predicted scores without a four-parameter logistic mapping.

\subsection{Comparison with Existing Methods}

Table~\ref{tab:performance-comparison} compares GSIP-QA with IQA methods \cite{mittal2013,venkatanath2015,su2020,zhang2020,wang2023clipiqa}, a VQA method \cite{wu2022}, and 3DQA methods \cite{wan2026,zhang2023mmpcqa}. GSIP-QA ranks first across all reported metrics on both 3DGS-QA and MUGSQA. On 3DGS-QA, GSIP-QA is the only method that simultaneously achieves PLCC and SRCC values above 0.85 and an RMSE below 0.60. Compared with the strongest baseline for each metric, GSIP-QA improves PLCC, SRCC, and KRCC by 0.0472, 0.0742, and 0.0926, respectively, while reducing RMSE by 0.0795. On the larger MUGSQA dataset, GSIP-QA also achieves the highest scores. These results highlight the robustness of GSIP-QA and its ability to accurately predict perceptual quality across 3DGS datasets of different scales.

In cross-dataset evaluation, when transferring from 3DGS-QA to MUGSQA, GSIP-QA achieved relative PLCC gains of 7.30\% and 8.95\% over HyperIQA and DBCNN, respectively. In the reverse direction, the corresponding gains were 8.58\% and 2.34\%. These results support the cross-dataset transferability of GSIP-QA.

\subsection{Same-Content Ranking Diagnostics}

In addition to dataset-level metrics, we conducted a same-content ranking-violation diagnostic on 3DGS-QA to examine the model's ability to distinguish reconstructions of the same content but different subjective quality. Specifically, within each content, we formed sample pairs with unequal MOS values. We denote the predicted scores of the higher- and lower-MOS samples by $\hat{y}_h$ and $\hat{y}_l$. A pair is counted as a ranking violation when $\hat{y}_h<\hat{y}_l$.

\begin{figure}[t]
\centering
\includegraphics[width=\columnwidth]{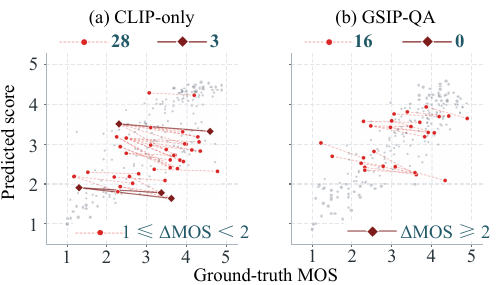}
\caption{Analysis of ranking violations among same-content sample pairs.}
\label{fig:ranking-violations}
\end{figure}

As shown in Figure~\ref{fig:ranking-violations}, for the intervals $1\leq\Delta\mathrm{MOS}<2$ and $\Delta\mathrm{MOS}\geq2$, the numbers of ranking violations decrease from 28 and 3 pairs for the rendered-view-only stream to 16 and 0 pairs for the full GSIP-QA, respectively. Thus, the full GSIP-QA produces fewer ranking violations than the rendered-view-only stream in the same-content diagnostic.

\setcounter{topnumber}{3}

\subsection{Ablation Studies}

We conducted three groups of ablation studies on 3DGS-QA. Table~\ref{tab:stream-combinations} compares CLIP alone, three two-stream configurations, and the full three-stream configuration. Adding the GRG representation to the two-stream baseline combining rendered-view and native Gaussian representations increases PLCC, SRCC, and KRCC from 0.8172, 0.7950, and 0.6117 to 0.8685, 0.8540, and 0.6822, while reducing RMSE from 0.6638 to 0.5224. These simultaneous improvements in correlation and prediction error show that GRG benefits both quality ordering and score prediction, confirming its complementarity to the two-stream baseline.

Table~\ref{tab:grg-measurements} examines direction drift, unsigned normal angle, and log edge length. Removing any measurement reduces all three correlation metrics and increases RMSE. The largest degradation occurs without the unsigned normal angle, followed by log edge length and direction drift. This pattern suggests that the three measurements jointly capture different aspects of local Gaussian relational geometry.

To examine the effect of representative relation selection on the distributions of GRG relational measurements, we selected the reconstructions with the highest and lowest MOS within each content in 3DGS-QA and computed the $W_1$ distances before and after selection. Across the 15 contents, the median $W_1$ distances for direction drift, unsigned normal angle, and log edge length increase from 0.0229, 0.0858, and 0.3021 to 0.0613, 0.1013, and 0.3351. We further averaged the three distances within each content, and the resulting average distance increases after selection for all 15 contents. This analysis shows that representative relation selection increases the separation between the relational-measurement distributions of high- and low-quality samples. The clearer separation after selection makes the retained relations more discriminative for quality prediction.

\begin{table}[t]
\centering
\begingroup
\small
\renewcommand{\tabularxcolumn}[1]{m{#1}}
\setlength{\tabcolsep}{3pt}
\renewcommand{\arraystretch}{1.05}

\begin{tabularx}{\columnwidth}{@{}Y|Y|Y|Y|Y|Y|Y@{}}
\hline
CLIP & Native & GRG & PLCC & SRCC & KRCC & RMSE \\
\hline
$\checkmark$ & $\checkmark$ & & 0.8172 & 0.7950 & 0.6117 & 0.6638 \\
$\checkmark$ & & $\checkmark$ & 0.7791 & 0.7584 & 0.5838 & 0.6935 \\
 & $\checkmark$ & $\checkmark$ & 0.5967 & 0.5828 & 0.4187 & 0.8181 \\
$\checkmark$ & & & 0.7089 & 0.6951 & 0.5141 & 0.9347 \\
$\checkmark$ & $\checkmark$ & $\checkmark$
& \textbf{0.8685} & \textbf{0.8540}
& \textbf{0.6822} & \textbf{0.5224} \\
\hline
\end{tabularx}
\endgroup

\caption{Ablation of representation-stream combinations.}
\label{tab:stream-combinations}
\end{table}

\begin{table}[t]
\centering
\begingroup
\small
\renewcommand{\tabularxcolumn}[1]{m{#1}}
\setlength{\tabcolsep}{4pt}
\renewcommand{\arraystretch}{1.05}

\begin{tabularx}{\columnwidth}{@{}C{0.36\columnwidth}|Y|Y|Y|Y@{}}
\hline
Configuration & PLCC & SRCC & KRCC & RMSE \\
\hline
w/o direction drift
& 0.8293 & 0.8110 & 0.6339 & 0.6136 \\
w/o unsigned normal angle
& 0.8131 & 0.7928 & 0.6113 & 0.6384 \\
w/o log edge length
& 0.8197 & 0.7951 & 0.6153 & 0.6269 \\
Full GSIP-QA
& \textbf{0.8685} & \textbf{0.8540}
& \textbf{0.6822} & \textbf{0.5224} \\
\hline
\end{tabularx}
\endgroup

\caption{Ablation of GRG relational measurements.}
\label{tab:grg-measurements}
\end{table}

\begin{table}[t]
\centering
\begingroup
\small
\renewcommand{\tabularxcolumn}[1]{m{#1}}
\setlength{\tabcolsep}{4.5pt}
\renewcommand{\arraystretch}{1.05}

\begin{tabularx}{\columnwidth}{@{}C{0.36\columnwidth}|Y|Y|Y@{}}
\hline
Configuration & PLCC & SRCC & KRCC \\
\hline
Chain only
& 0.8283 & 0.8059 & 0.6356 \\
Closure only
& 0.8259 & 0.8073 & 0.6385 \\
All-token per type
& 0.8215 & 0.7949 & 0.6125 \\
Shuffled relation-type
& 0.8368 & 0.8138 & 0.6344 \\
Plain MLP
& 0.8478 & 0.8237 & 0.6470 \\
Full GSIP-QA
& \textbf{0.8685} & \textbf{0.8540} & \textbf{0.6822} \\
\hline
\end{tabularx}
\endgroup

\caption{Ablation of GRG design choices.}
\label{tab:selection-and-type}
\end{table}

Table~\ref{tab:selection-and-type} evaluates four GRG design choices. Using both relation types raises PLCC from 0.8283 for Chain only and 0.8259 for Closure only to 0.8685. Neither single-type configuration is higher on all three metrics. Compared with all-token aggregation, the full configuration improves PLCC by 0.0470, SRCC by 0.0591, and KRCC by 0.0697. Shuffling relation types reduces PLCC to 0.8368, while replacing the structured readout with the parameter-matched MLP reduces it to 0.8478. Both also lower SRCC and KRCC. Together, these comparisons support relation-type complementarity, representative relation selection, type preservation, and structured readout.

\section{Conclusion}

We propose GRG to explicitly represent the local relational geometry of neighboring Gaussian primitives as an independent source of structural information. Building on GRG, we develop GSIP-QA, a no-reference 3DGS quality assessment method that fuses rendered-view, native Gaussian, and GRG representations. GSIP-QA establishes new state-of-the-art results on 3DGS-QA and MUGSQA. Ablation studies and comparative analyses support the contribution of GRG and its main design choices, while the same-content ranking diagnostic shows that the full model produces fewer ranking violations than the rendered-view-only stream. Overall, local Gaussian relational geometry provides complementary information to rendered-view and native Gaussian representations for quality prediction. Future work will examine GRG under broader scene content and distortion conditions.

\section*{Acknowledgments}

This work was supported in part by the National Natural Science Foundation of China under Grant No. 62371254.

\bibliography{references}

\end{document}


\twocolumn
\titleformat{\section}[block]{\large\bfseries\centering}{}{0pt}{}
\ifcsname lx@frontmatterhere\endcsname
\title{Appendix}
\maketitle
\else
\section*{Appendix}
\fi
\titleformat{\section}[hang]{\large\bfseries\raggedright}{\thesection}{0.65em}{}

\ifcsname lx@frontmatterhere\endcsname
\setcounter{secnumdepth}{2}
\renewcommand{\thesubsection}{\Alph{subsection}}
\let\AppHeading\subsection
\newcommand{\AppTopic}[1]{\subsubsection*{#1}}
\else
\appendix
\setcounter{secnumdepth}{1}
\let\AppHeading\section
\let\AppTopic\subsection
\fi
\setcounter{equation}{0}
\renewcommand{\theequation}{A\arabic{equation}}
\setcounter{table}{4}
\renewcommand{\thetable}{\arabic{table}}
\setcounter{figure}{4}
\renewcommand{\thefigure}{\arabic{figure}}

\AppHeading{GRG Construction and Feature Fusion}
\label{sec:appendix-method-details}

When reconstructions of the same scene look similar overall, the CLIP stream often misses distortions along boundaries and fine structures. GRG models local geometric relations among neighboring Gaussian centers, making quality prediction more sensitive to these local degradations.

\AppTopic{From Gaussian Centers to the GRG Descriptor}
\label{subsec:appendix-grg-construction}

Since 3DGS primitives lack explicit mesh connectivity, GRG builds a directed KNN graph ($K=20$) over Gaussian centers. We uniformly sample up to 2,048 anchors across primitive indices, branching from each anchor $i$ to four selected neighbors $j \in \mathcal{N}(i)$ and from each $j$ to two neighbors $k \in \mathcal{N}(j)$ distinct from $i$. Each resulting triplet $(i,j,k)$ defines two paths sharing their first two edges: a chain $i \rightarrow j \rightarrow k$ and a closure $i \rightarrow j \rightarrow k \rightarrow i$. Even when $i$ lies outside $\mathcal{N}(k)$, the closure adds the return edge $k \rightarrow i$, supplying a third edge length and normal angle while returning the projection sequence to the anchor plane.

Each path is encoded as an 8-dimensional token recording the relation type, direction drift, three log edge lengths, and three unsigned normal angles, with the two return-edge entries set to zero in chain tokens. To suppress redundant candidates and extreme outliers, GRG ranks chains and closures separately. Within each type, the median and median absolute deviation (MAD) of each numerical entry across candidates determine its center and scale, and each token's robust distance to the median vector is the root mean square of its standardized deviations. Up to 64 tokens with the smallest distances are retained per type.

Each relation type is then summarized into an 8-dimensional block: four entries record the mean, median, MAD, and 0.9 quantile of direction drift, and four record the mean and MAD of log edge length and unsigned normal angle over valid edges. Concatenating both blocks yields the 16-dimensional GRG descriptor.

\AppTopic{Reference Planes, Normal Angles, and Direction Drift}
\label{subsec:appendix-geometric-interpretation}

At each Gaussian center, PCA on the coordinates of its 20 nearest neighbors defines a local reference plane, whose normal is the unit eigenvector associated with the smallest eigenvalue of the neighborhood covariance matrix. Unlike the rotation attribute, which describes a single Gaussian's orientation, this PCA normal reflects the spatial arrangement of neighboring centers.

Based on these planes, the unsigned normal angle measures the tilt between the endpoint planes of an edge, whereas direction drift captures the net angular change along a path. Specifically, we project the first edge onto the anchor plane, reproject it step by step onto each subsequent plane, and compute the angle between the initial and final directions. For a chain, the two directions lie in the planes at $i$ and $k$, respectively. For a closure, the final projection returns the direction to the plane at $i$ so both directions are compared in a common frame. As a result, paths with similar pairwise tilts can still yield different drift depending on the initial edge direction and projection order.

\AppTopic{Rendered Views and Native Gaussian Attributes}
\label{subsec:appendix-other-representations}

The rendered-view stream takes 12 RGB views per reconstruction with fixed camera poses across distorted versions of the same content to preserve view correspondence. A frozen CLIP ViT-L/14 encoder maps each view to an $\ell_2$-normalized 768-dimensional vector, giving a $12 \times 768$ representation.

For the native Gaussian stream, the N3-EMA autoencoder takes 59 attributes per Gaussian (center, opacity, scales, rotation, and spherical harmonic coefficients) with layer widths $59 \rightarrow 128 \rightarrow 64 \rightarrow 128 \rightarrow 59$. Groupwise reconstruction balances the contributions of the attribute groups, while the subset consistency loss encourages different primitive subsets from the same reconstruction to yield similar pooled features. Applying mean and max pooling over the primitives in each draw produces two 64-dimensional vectors, which are concatenated with $\log(1+N)$ for a reconstruction of $N$ primitives to form a 129-dimensional native Gaussian descriptor.

Finally, GSIP-QA broadcasts the sample-level native Gaussian and GRG representations across all 12 views, fuses them with each view's CLIP feature, and aggregates the 12 fused representations via mixed mean and attention pooling into a single vector for quality regression.

\FloatBarrier

\AppHeading{Ablation Studies and Distribution Analysis}
\label{sec:appendix-design-experiments}

\AppTopic{Neighborhood Statistics and GRG Readouts}
\label{subsec:appendix-readout-comparison}

\begin{table}[!b]
\centering
\appendixwidetablefont
\setlength{\tabcolsep}{2.4pt}
\renewcommand{\arraystretch}{1.148}
\setlength{\belowcaptionskip}{-\dp\strutbox}
\begin{tabularx}{\columnwidth}{@{}C{0.40\columnwidth}|Y|Y|Y|Y@{}}
\hline
Configuration & PLCC & SRCC & KRCC & RMSE \\
\hline
Neighborhood statistics & 0.8332 & 0.8168 & 0.6348 & 0.5763 \\
GRG + plain MLP & 0.8478 & 0.8237 & 0.6470 & 0.5527 \\
GRG + structured readout & \textbf{0.8685} & \textbf{0.8540} & \textbf{0.6822} & \textbf{0.5224} \\
\hline
\end{tabularx}
\caption{Neighborhood statistics and GRG readouts on 3DGS-QA.}
\label{tab:appendix-readout-comparison}
\end{table}

Table~\ref{tab:appendix-readout-comparison} compares unordered neighborhood statistics with GRG under two readout designs on 3DGS-QA. While the neighborhood baseline summarizes unordered distances and normal angles without tracking changes along a path, GRG organizes local measurements into ordered chain and closure paths. Even with a plain MLP that processes the 16-dimensional descriptor as a single vector, GRG raises PLCC from 0.8332 to 0.8478 and lowers RMSE from 0.5763 to 0.5527, with consistent gains in SRCC and KRCC. Replacing the plain MLP with the structured readout, which models the chain and closure blocks separately, further improves PLCC to 0.8685, SRCC to 0.8540, and KRCC to 0.6822 while reducing RMSE to 0.5224. These results confirm that both ordered paths and keeping chains and closures distinct at readout improve prediction accuracy.

\begin{table}[!t]
\centering
\appendixwidetablefont
\renewcommand{\arraystretch}{1.0744}
\setlength{\tabcolsep}{2.4pt}
\begin{tabularx}{\columnwidth}{@{}Y|Y|Y|Y|Y|Y|Y@{}}
\hline
Native & CLIP & GRG & PLCC & SRCC & KRCC & RMSE \\
\hline
$\checkmark$ &  &  & 0.3247 & 0.3017 & 0.2086 & 1.0092 \\
 & $\checkmark$ &  & 0.7089 & 0.6951 & 0.5141 & 0.9347 \\
 &  & $\checkmark$ & 0.3799 & 0.3537 & 0.2470 & 0.9326 \\
 & $\checkmark$ & $\checkmark$ & 0.7791 & 0.7584 & 0.5838 & 0.6935 \\
$\checkmark$ &  & $\checkmark$ & 0.5967 & 0.5828 & 0.4187 & 0.8181 \\
$\checkmark$ & $\checkmark$ &  & 0.8172 & 0.7950 & 0.6117 & 0.6638 \\
$\checkmark$ & $\checkmark$ & $\checkmark$ & \textbf{0.8685} & \textbf{0.8540} & \textbf{0.6822} & \textbf{0.5224} \\
\hline
\end{tabularx}
\caption{Ablation of representation-stream combinations.}
\label{tab:stream_ablation}
\end{table}

\begin{table}[!t]
\centering
\appendixwidetablefont
\renewcommand{\arraystretch}{1.0744}
\setlength{\tabcolsep}{2.4pt}
\begin{tabularx}{\columnwidth}{@{}C{0.40\columnwidth}|Y|Y|Y|Y@{}}
\hline
Configuration & PLCC & SRCC & KRCC & RMSE \\
\hline
Random & 0.8467 & 0.8268 & 0.6498 & 0.5519 \\
Trimmed & 0.8526 & 0.8425 & 0.6660 & 0.5541 \\
Representative & \textbf{0.8685} & \textbf{0.8540} & \textbf{0.6822} & \textbf{0.5224} \\
\hline
\end{tabularx}
\caption{Effect of relation selection and aggregation on 3DGS-QA.}
\label{tab:appendix-selection-strategies}
\end{table}

\needspace{5\baselineskip}
\AppTopic{Contributions of the Three Representation Streams}
\label{subsec:appendix-stream-combinations}

Table~\ref{tab:stream_ablation} extends the ablation in Table~2 of the main paper to all seven stream combinations on 3DGS-QA. Since the GRG stream encodes only local relationships among Gaussian centers without visual appearance or primitive attributes, it reaches a modest PLCC of 0.3799 when used alone. However, adding GRG brings clear gains to every other configuration: it raises PLCC from 0.3247 to 0.5967 for Native and from 0.7089 to 0.7791 for CLIP. On top of the strongest two-stream baseline combining CLIP and Native, incorporating GRG further increases PLCC from 0.8172 to 0.8685 and SRCC from 0.7950 to 0.8540, while reducing RMSE from 0.6638 to 0.5224. This confirms that local structural organization complements the appearance cues from CLIP and the per-Gaussian attributes from Native, improving both quality ranking and score prediction.

\AppTopic{Relation Selection and Distribution Analysis}
\label{subsec:appendix-selection-analysis}

Aggregating all candidate tokens within each relation type yields a PLCC of 0.8215 on 3DGS-QA. In Table~\ref{tab:appendix-selection-strategies}, we compare representative selection against two alternatives: random selection and trimmed statistics. Specifically, random selection uniformly samples up to 64 complete tokens per type before applying the same aggregation, whereas trimming operates independently on each measurement within a type, discarding the lowest and highest 10\% of values so that different measurements may come from different subsets of paths. While both alternatives outperform all-token aggregation, representative selection achieves the highest correlations and the lowest RMSE. Unlike random sampling, which can still draw extreme outliers, selecting complete tokens near each type's robust center captures typical local relationships and suppresses tail noise while keeping all measurements from each path together.

\begin{table}[!t]
\centering
\appendixwidetablefont
\setlength{\tabcolsep}{2.4pt}
\renewcommand{\arraystretch}{1.08}
\begin{tabularx}{\columnwidth}{@{}C{0.298\columnwidth}|C{0.210\columnwidth}|C{0.189\columnwidth}|Y@{}}
\hline
Measurement & \rule{0pt}{11.8pt}Median $\widehat W_1$ (candidates) & \rule{0pt}{11.8pt}Median $\widehat W_1$ (selected) & Contents with higher $\widehat W_1$ \\
\hline
Direction drift & 0.0229 & 0.0613 & 15 / 15 \\
Unsigned normal~angle & 0.0858 & 0.1013 & 15 / 15 \\
Log edge length & 0.3021 & 0.3351 & 11 / 15 \\
\hline
\end{tabularx}
\caption{Separation between high- and low-MOS reconstructions before and after relation selection.}
\label{tab:representative_wasserstein_summary}
\end{table}

\begin{figure}[!t]
\centering
\includegraphics[width=0.932\columnwidth]{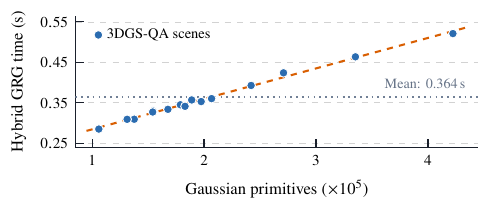}
\caption{Hybrid GRG construction time as a function of the number of Gaussian primitives.}
\label{fig:appendix-grg-scaling}
\end{figure}

We further extend the distribution comparison in \mbox{Figure~2} of the main paper to all 15 contents in 3DGS-QA. For each content, we pair its highest- and lowest-MOS reconstructions and compare their empirical distributions for each relational measurement before and after selection. In each case, distribution separation is measured by the one-dimensional Wasserstein distance $\widehat W_1$, approximated using 55-bin histograms normalized over the plotted range, where a larger $\widehat W_1$ indicates clearer separation. As reported in Table~\ref{tab:representative_wasserstein_summary}, representative selection raises the median $\widehat W_1$ across contents for all three measurements: direction drift increases from 0.0229 to 0.0613, unsigned normal angle from 0.0858 to 0.1013, and log edge length from 0.3021 to 0.3351. Across individual contents, $\widehat W_1$ increases in all 15 cases for direction drift and unsigned normal angle, and in 11 of 15 cases for log edge length, while the mean of the three distances is higher after selection in all 15 contents.

\AppHeading{Computational Cost}
\label{sec:appendix-computational-cost}

To evaluate computational efficiency, we measure both the GRG descriptor construction time and the total inference time of GSIP-QA on one original reconstruction from each of the 15 scenes in 3DGS-QA. Here, GRG construction spans the process from the Gaussian centers in the PLY file to the 16-dimensional descriptor, where the hybrid implementation estimates local plane normals and computes relation measurements in batches on the GPU while handling the remaining steps on the CPU.

Figure~\ref{fig:appendix-grg-scaling} shows how GRG construction time varies with scene size. As the number of Gaussian primitives increases from 106k (\textit{hat}) to 422k (\textit{bench}), construction time rises from 0.2854\,s to 0.5212\,s. Across all 15 scenes, the full \mbox{GSIP-QA} pipeline takes 1.5027\,s per reconstruction on average, of which GRG construction accounts for 0.3638\,s, or roughly a quarter of the total inference time.

\FloatBarrier